\documentclass[preprint,aps,amsmath,superscriptaddress,nofootinbib]{revtex4}
\usepackage{dcolumn}
\usepackage{bm}
\usepackage{epsfig}
\usepackage{graphicx}
\usepackage{amsmath}
\usepackage{amssymb}
\usepackage{mathrsfs}
\usepackage{color}
\usepackage[usenames,dvipsnames]{xcolor}
\usepackage{hyperref}
\usepackage{braket}
\usepackage{multirow}
\usepackage{array}
\usepackage{feynmp-auto}
\usepackage{slashed}
\usepackage{rotating}
\usepackage{tikz}
\usepackage{caption}
\usepackage{subcaption}
\usepackage{booktabs}
\usepackage{ulem}
\definecolor{darkgreen}{rgb}{0.13,0.55,0.13}
\definecolor{or}{rgb}{0.88,0.43,0.02}

\newcommand{\cl}[1]{{\textbf{\textcolor{or}{[CL: #1]}}}}

\usepackage{amsfonts}

\def\be{\begin{equation}}
\def\ee{\end{equation}}
\def\bea{\begin{eqnarray}}
\def\eea{\end{eqnarray}}

\newcommand{\pv}{{\bf p}}

\newcommand{\Dc}{{\cal D}}

\newcommand{\Hc}{{\cal H}}

\newcommand{\as}{\alpha_s}

\newcommand{\Otsosing}{\braket{\mathcal{O}^{\Hc}(^3S_1^{[1]})}}
\newcommand{\Otsooct}{\braket{\mathcal{O}^{\Hc}(^3S_1^{[8]})}}

\newcommand{\comment}[1]{}

\newcommand{\nbar}{\bar{n}}
\newcommand{\nbs}{\slashed{\bar{n}}}

\newcommand{\vn}{\vec{n}}
\newcommand{\uhat}{\hat{u}}
\newcommand{\vw}{\vec{w}}
\newcommand{\vwh}{\hat{\vec{w}}}
\newcommand{\kperp}{\vec{k}_\perp}
\newcommand{\Eop}{\mathcal{E}}
\newcommand{\Enb}{\mathcal{E}_{\nbar}}
\newcommand{\zhat}{\hat{z}}
\newcommand{\Tr}{{\rm Tr}}
\newcommand{\dd}{{\rm d}}

\def\slashchar#1{\setbox0=\hbox{$#1$}           
   \dimen0=\wd0                                 
   \setbox1=\hbox{/} \dimen1=\wd1               
   \ifdim\dimen0>\dimen1                        
      \rlap{\hbox to \dimen0{\hfil/\hfil}}      
      #1                                        
   \else                                        
      \rlap{\hbox to \dimen1{\hfil$#1$\hfil}}   
      /                                         
   \fi}

\begin{document}

\title{Quarkonium fragmenting energy correlators}
\author{Marston Copeland}
\affiliation{Theoretical Division, MS.~B283,
Los Alamos National Laboratory, Los Alamos, NM 87545, USA}
\author{Sean Fleming}
\affiliation{Department of Physics, University of Arizona, Tucson, AZ 85721, USA}
\author{Tyler Krasnigor}
\affiliation{Department of Physics, University of Arizona, Tucson, AZ 85721, USA}

\preprint{LA-UR-26-30905}

\date{\today}

\begin{abstract}
    We consider fragmenting energy correlators (FECs) for quarkonium states as novel probes of quarkonium production at high energy colliders. In the collinear limit, where the angle between the quarkonium state and the surrounding radiation becomes small, we outline the various hierarchies between the collinear scale and the intrinsic scales involved during quarkonium production. As an example, we study the quarkonium energy correlator for $e^+e^-$ collisions at large $Q^2$, and show that the cross section can be factorized in terms of the quarkonium FEC. We calculate the matching of the FEC onto NRQCD under two different hierarchies of scales and demonstrate that these two regions access different quarkonium production mechanisms. In a numerical analysis, we discuss how the two matching calculations can be combined consistently to make predictions for the total cross section. We observe the dead-cone effect in the quarkonium FECs and discuss how this observable can provide valuable constraints on the LDMEs of NRQCD.
\end{abstract}

\maketitle

\section{Introduction}
%
Quarkonium particles, such as the $J/\psi$ and $\Upsilon(1S)$ mesons, have played important historical roles for understanding hadronization due to their simple internal structure. In particular, the study of quarkonium production at colliders is a longstanding, theoretically rich, endeavor due to the many energy scales that appear in the process \cite{Bodwin:1994jh}. To a large degree, these scales are widely separated so that the full range of hadronization dynamics, from the production of highly energetic partons to the binding of the heavy $Q\bar{Q}$ can be systematically organized, providing deep insight into the nature of bound states in QCD. 

A popular tool for studying quarkonium production is an effective field theory known as non-relativistic QCD (NRQCD) \cite{Bodwin:1994jh}. When applied to production cross sections, NRQCD allows the dynamics above and below the scale $2m_Q$ to be factorized, where $m_Q$ is the mass of the heavy quark. The physics above the scale $2m_Q$ encodes the production of a heavy $Q\bar{Q}$ pair and can be organized in a perturbative series of $\alpha_s(2m_Q) \ll 1$. The physics below the scale $2m_Q$ is lumped into matrix elements of low-energy operators in the effective field theory. In the collinear factorization framework, these low-energy operators are the famous long distance matrix elements (LDMEs) of NRQCD. While NRQCD has been successful in many instances at describing quarkonium production \cite{Fleming:1997fq, Yuan:2000cn, Beneke:1998re, Chu:2024fpo, Maxia:2024cjh, Bodwin:2010fi, Braaten:2002fi, Hagiwara:2003cw, Bodwin:2008nf, Hoang:2002ae, Brambilla:2010cs, Braaten:1994xb, Braaten:1994vv} , there are several deficiencies that still need to be addressed. One such problem is that the LDMEs for various quarkonium states are still poorly determined. In any extraction, choices such as kinematic cuts, which data to include, the resummation of logarithms can give wildly different values for the parameter extractions \cite{Butenschoen:2011yh,Butenschoen:2012qr,Chao:2012iv,Bodwin:2014gia, Brambilla:2024iqg}. Moreover, the uncertainties on the LDMEs remain huge, often on the order of 100\% \cite{Ha:2026mct}, preventing any future high precision quarkonium studies. Therefore, new observables and measurements are needed in order to better constrain these theory parameters.

Energy correlators, which are energy weighted cross sections differential in the angle between measured particles, have recently become popular tools for studying hadronization dynamics \cite{Dixon:2019uzg,Chen:2019bpb,Chen:2020vvp,Lee:2022uwt,Lee:2024icn,Lee:2026zyl}. They are theoretically attractive observables due to their intrinsic infrared safety, since weighting a cross section by the energy of the measured particles automatically protects against soft divergences. Experimentally, measurements of energy correlators are also relatively straightforward \cite{Electron-PositronAlliance:2025fhk, ALEPH:1990vew, ALICE:2024dfl}. Additionally, when the angle between the measured particles, denoted by $\theta$, becomes small, energy correlators enter a collinear limit such that $Q\theta \ll Q$, where $Q$ is a perturbative hard scale in the collision, allowing for a clean factorization of the cross section \cite{Dixon:2019uzg}. What is particularly interesting about the collinear limit is that energy correlators become sensitive to the intrinsic confining scales of QCD as $Q\theta$ approaches $\Lambda$, where $\Lambda$ is the scale of hadronization. This is clear, because observables such as the energy-energy correlator exhibit clear scaling behavior predicted by perturbative QCD calculations for $Q\theta \gg \Lambda$, but this prediction deviates markedly from experimental measurements at around $Q\theta \sim \Lambda$ as the correlator becomes non-perturbative. The transition from perturbative to non-perturbative scaling in the EEC for light hadrons is still an open problem, although recent progress has been made by identifying a fundamental connection between the EEC and dihadron fragmentation functions \cite{Lee:2025okn,Kang:2025zto,Chang:2025kgq,Pitonyak:2025lin,Pitonyak:2023gjx,Rogers:2024nhb,vonKuk:2025kbv}.

Recently, the quarkonium energy correlator (QEC) was introduced as a novel observable \cite{Chen:2024nfl, Ee:2026cml} to combine these two topics, quarkonium production and energy correlators. This observable identifies a quarkonium final state in the process and weights the cross section by the energy of the radiation coming off the $Q\bar{Q}$ pair. The QEC provides an interesting observable to constrain the LDMEs because different angular regimes have been shown to be sensitive to the different production mechanisms for quarkonium \cite{Chen:2024bpj}. However, as it is defined in Ref. \cite{Chen:2024bpj}, the standard QEC is not properly suited to handle quarkonia produced at large center of mass energies, where the quarkonium can be produced via fragmentation or fragmentation within a jet. When fragmentation dominates, large logarithms of  $Q/(2m_Q)$ appear which can spoil the perturbative convergence. To make matters worse, in the collinear limit, more large logarithms of $\theta$ or even $Q\theta/(2m_Q)$ can all appear, leading to collinear enhancements of the cross section and ruining the perturbative series if they are not addressed. To tame these logarithms and accurately capture the dynamics between the different scales appearing in the QEC, $Q, 2m_Q, Q\theta$, etc., a more sophisticated treatment of the QEC is required. 

With these points under consideration, in this paper we propose a new approach to factorize the QEC in terms of a fragmenting energy correlator (FEC) with an identified quarkonium particle in the final state. We study two-point QECs so that the soft radiation occurring during parton showers is suppressed, allowing the production mechanisms during the fragmentation of the quarkonium to be systematically controlled. Moreover, we discuss the various hierarchies of scales that can appear within the FEC for quarkonium production and how the FEC can be properly matched onto NRQCD under these different hierarchies.  Our program will be theoretically similar to study of quarkonium production in jets \cite{Baumgart:2014upa,Bain:2016clc,Bain:2017wvk,Kang:2017yde,Dai:2017cjq,Wang:2025drz, Copeland:2025osx, Wang:2026dul, Ha:2026mct, Ha:2026riu}, since our calculation will be sensitive to quarkonium particles being produced through different mechanisms during the parton shower, although we emphasize that we are not technically studying jets in this work.

The paper is structured as follows. In Sec. \ref{sec:formalism} we review the formalisms for NRQCD factorization and energy-correlators and provide a definition for the FEC that will be used throughout the paper. In Sec. \ref{sec:fec}, we factorize the QEC for $e^+e^-\to \Hc +X$ in terms of the FEC which is valid at large momentum transfers, $Q \gg M_\Hc$, and small angles, $\theta \ll 1.$ We then calculate the FEC exactly by matching onto NRQCD for two different kinematic regimes, $Q\theta \gg M_\Hc$ and $Q\theta \sim M_\Hc$. We outline key differences between the two calculations and discuss the evolution equation for the FEC under the two limits. Next, in Sec. \ref{sec:numerics}, we perform a numerical analysis with our results to highlight the key features of the QEC in the different regions within the collinear limit. We then make a prediction for the  $J/\psi$ and $\Upsilon(1S)$ small angle QECs in $e^+e^-$ collisions at large $Q$ and compare against simulations from PYTHIA. We find good agreement, although the PYTHIA results have large uncertainties. Finally, we conclude and discuss how FEC-type observables can be used to illuminate and constrain many aspects of quarkonium production in the future.

\section{Formalism and notation}
\label{sec:formalism}

In this analysis we will use a combination of soft collinear effective theory (SCET) \cite{Bauer:2000ew, Bauer:2001yt, Bauer:2002nz} and NRQCD \cite{Bodwin:1994jh} to derive factorization theorems for and calculate the QECs. In this section, we review the background material required for this.

\subsection{Light-cone kinematics and power counting}
\label{sec:pc}

Define the the light-cone vectors $n=(1,0,0,1)$ and $\nbar=(1,0,0,-1)$, which satisfy
$n^2=\nbar^2=0$ and $n\cdot\nbar=2$. Any four-momentum is decomposed as $p = (p^+, p^-, p_\perp)$
\be
  p^- \equiv \nbar\cdot p = E+p^z,\qquad
  p^+ \equiv n\cdot p = E-p^z,\qquad
  p_\perp = (p_x, p_y).
\ee
Note here $E=\tfrac12\left(p^-+p^+\right)$ and on shell particles satisfy $p^+=(p_\perp^2+m^2)/p^-$. A momentum collinear to the $n$ direction scales as
\be
  (p^+,p^-,p_\perp)\sim Q\,(\lambda^2,\,1,\,\lambda),
\label{eq:colscaling}
\ee
with $\lambda\ll1$ the SCET expansion parameter. For the factorization derived below it is sufficient to work in SCET$_{\rm I}$.

In our combined SCET + NRQCD approach, the quarkonium mass will play two distinct roles in each effective theory. When deriving the factorization theroem for the QEC using SCET, we are concerned only about highly collinear partons and at the large center of mass energies we are working with, we adopt the mass counting
\be
  m\;\sim\;Q\lambda^2 ,
\label{eq:masscount}
\ee
which agrees with the usual SCET$_{\rm I}$ counting such that masses are power suppressed relative to the transverse momentum, $m\ll p_\perp\sim Q\lambda$. 

The QEC will be differential in the angle between the identified quarkonium state and the surrounding radiation and can be written in terms of the variable, 
\begin{equation}
    z=\frac{1-\cos\theta}{2}
\end{equation}
where $\theta$ is the average quarkonium-radiation angle. When $z$ is small, the relevant intrinsic energy scale for the QEC is $Q\sqrt{z}$ which is related to the relative transverse momentum between the quarkonium and the radiation. 

Under our power counting, the angle between two collinear particles carries no mass dependence at leading power. As it is typically defined, the energy correlator measurement operator does not obey this power-counting and mixes terms with different powers of $\lambda$. In our work, we will use the energy-flow operators in SCET that are homogeneous in the in the $\lambda$ power counting and independent of the mass. The mass corrections can then be restored systematically as explicit subleading-power detector operators. After running the SCET operators down to the scale $2m_Q$, where they are subsequently matched onto NRQCD, the mass is kept exactly in the perturbative calculation of the matching coefficients onto the NRQCD LDMEs. The discussion for how to construct these homogeneous energy flow operators using stereographic projections can be found in Appendix \ref{app:stereo}

In the collinear limit that we are working, we will power count $Q\sqrt{z}$ as small. The exact size, however, depends on the origin of the measured radiation surrounding the quarkonium. This radiation can be produced in three distinct ways: (i) via collinear splittings as the parton showers down to the scale at which the $Q\bar{Q}$ is formed, (ii) as perturbative radiation during the actual production of the $Q\bar{Q}$, or (iii) as non-perturbative radiation during the hadronization of the $Q\bar{Q}$. These three scenarios can be understood by organizing the collinear scale $Q\sqrt{z}$ in various hierarchies with the quarkonium mass scale,
\begin{enumerate}
\renewcommand{\labelenumi}{\roman{enumi}.}
    \item $2m_Q \ll Q\sqrt{z} \sim Q\lambda\ll Q$
    
    \item $2m_Q \sim Q\sqrt{z} \sim Q\lambda^2  \ll Q$
    
    \item $Q\sqrt{z} \sim Q\lambda^n\ll 2m_Q\ll Q$.
\end{enumerate}
where in hierarchy (iii), $n>2$. In the present analysis, we restrict ourselves to cases (i) and (ii) and explore the consistency between the regimes. Case (iii) is theoretically interesting because, in this regime, any and all angular dependence for the QEC stems from soft or ultrasoft radiation under the NRQCD power-counting\footnote{The soft scale referred to here is the soft scale of NRQCD, $mv$, and is not to be confused with the soft in SCET, which scales as $Q\lambda$. }, for example during color-octet $Q\bar{Q}$ transitions to color singlet states. Therefore, the QEC in this region will match onto non-perturbative, $z-$dependent matrix elements in NRQCD, similar to the recently developed soft transition function in the TMD framework \cite{Copeland:2025vop} and angular measurements here will probe the core physics associated with the hadronization of the quarkonium. However, this analysis is more challenging since it is the study of a non-perturbative sector, so we leave such a study for future work.

\subsection{Production in NRQCD}

Quarkonium production in NRQCD is typically organized as a double expansion in $\as(2m_Q)$
and in the small relative velocity of the heavy quarks, $v\ll1$, which is the power counting parameter of NRQCD. Matching the production cross section for a quarkonium state $\Hc$ onto NRQCD effectively factorizes it into two components: (1) perturbative partonic cross sections describing the production of intermediate $Q\bar{Q}$ pairs in the configuration $\kappa = ^{2s+1}L_J^{[c]}$ and (2) low-energy effective theory matrix elements describing the hadronization of the $Q\bar{Q}$ into the final state quarkonia. In the collinear factorization framework, this can be written schematically as
\be
  \dd\sigma(\Hc) = \sum_\kappa \dd\hat\sigma(Q\bar Q[\kappa])\;
  \braket{\mathcal{O}^{\Hc}(\kappa)} .
\ee
The short-distance coefficients $\dd\hat\sigma(Q\bar Q[\kappa])$ are perturbatively calculable as a series in $\as(2m_Q)$ and the LDMEs
$\braket{\mathcal{O}^{\Hc}(\kappa)}$ are universal constants that scale with definite powers of $v$. In this work, we will concern ourselves with S-wave vector quarkonium states, like the $J/\psi$ and $\Upsilon(1S)$. For these particles, the leading channels are $^3S_1^{[1]}$ which goes as $v^3$ and the subleading channels are the color-octet channels, $^3S_1^{[8]},\,^1S_0^{[8]},\,^3P_J^{[8]}$ which are traditionally thought to scale as $v^7$ (although recent work argues that the $^1S_0^{[8]}$ and $^3P_J^{[8]}$ go as $v^6$ while the $^3S_1^{[8]}$ goes as $v^7$ \cite{Copeland:2026yqa}).
 

\subsection{Energy correlators and their collinear limit}

Energy correlators \cite{Basham:1978bw,Basham:1978zq} are built from the energy-flow operator
\cite{Sveshnikov:1995vi,Hofman:2008ar}
\be
  \Eop(\vn)=\lim_{r\to\infty}r^2\int_{0}^{\infty}\dd t\;
  \hat n^{\,i}\,T_{0i}(t,r\vn),
\label{eq:Estd}
\ee
which acts on an asymptotic out state of definite momentum as
$\Eop(\vn)\ket{p}=E_p\,\delta^{(2)}(\vn-\hat p)\ket{p}$, with
$\int\dd\Omega\,\delta^{(2)}(\vn-\hat p)=1$. Note that the energy $E_p$ measured by Eq.~\eqref{eq:Estd} is not homogeneous in the $\lambda$ power
counting of Eq.~\eqref{eq:colscaling} since $E_p=\tfrac12(p^-+p^+)\simeq\tfrac12 p^-$. The
$p^+$ contribution is down by $\mathcal{O}(\lambda^2)$ and should instead be produced by a subleading operator, as discussed in Appendix \ref{app:stereo}. We therefore define an energy-flow operator that projects out the $-i$ component of the stress tensor rather than its $0i$ component,
\be
  \Enb(\vn)\;\equiv\;\lim_{r\to\infty}\frac{r^2}{2}\int_{0}^{\infty}\dd t\;
  \nbar_\alpha\,\hat n^{\,i}\,T^{\alpha i}(t,r\vn),
\qquad
  \Enb(\vn)\ket{p}=\frac{\nbar\cdot p}{2}\,\delta^{(2)}(\vn-\hat p)\ket{p} .
\label{eq:Enb}
\ee

A popular observable is the two-point energy-energy correlator (EEC) which is
the energy-weighted cross section differential in the angle between two detectors, ${\cal E}(\vec{n}_1){\cal E}(\vec{n}_2)$, sometimes written in terms of the energy flow operators acting on the hadronic currents. In the
collinear limit, $\vn_1\cdot\vn_2\to1$, the EEC factorizes into an inclusive hard function and
a collinear jet function. For example, for the EEC in $e^+e^- \to {\rm hadrons}$, a collinear factorization yields \cite{Dixon:2019uzg,Chen:2020vvp}
\begin{equation}
    \frac{d\sigma}{dz} = \frac14\sum_i\int_0^1\!\! dx ~x^4 H_i(x, Q,\mu)\,J_i(x^2 z,\mu)
\end{equation}
where $H_i$ is the hard function and $J_i$ is the energy weighted jet function describing a collinear parton $i$ going to the inclusive final state. The quark jet function is defined as
\begin{equation}
\begin{aligned}
     J_q(\zhat,\mu) = &\frac{1}{2 N_c}\sum_X \sum_{j,k \in X} \frac{p^-_j p^-_k}{x^2 Q^2}\,
\delta\bigg(\zhat -x^2\frac{1-n_{j}\cdot n_{k}}{2}\bigg)\\
&\times (2\pi)^3\, \delta\bigg({xQ} - p_X^-\bigg)\, \delta^{(2)}\big(\pv^X_{\perp}\big)\,
    {\rm Tr}\Big[\bra{0}\slashed{\bar{n}}\chi_{n}(0)\ket{X}\bra{X}\bar{\chi}_{n}(0) \ket{0}\Big]\,. 
\end{aligned}
\label{eq:QCDJetFunc}
\end{equation}
where $\zhat\equiv x^2z$ is the rescaled angle used in Sec.~\ref{sec:defn} and
$\chi_n=W_n^\dagger\xi_n$ is the collinear gauge-invariant quark field. The gluon FEC is defined
analogously with $\chi_n\to\mathcal{B}^{\mu}_{n\perp}$ and $1/(2N_c)\to1/(2(N_c^2-1))$. Note the power of $x^4$ in the factorization which differs from what is typically seen \cite{Dixon:2019uzg}. This comes from factorizing the differential cross section instead of the cumulant definition.

In this analysis, we generalize this factorization so that one of the detected particles in the jet function is required to
be a quarkonium state. This generalization requires the introduction of the fragmenting energy correlator.

\subsection{Fragmenting energy correlators}
\label{sec:defn}

In this work we will study two-point QECs. We are interested in observables where one of the two detectors is placed on an identified quarkonium state. Therefore, we define modified energy measurement operators, one which tags the quarkonium and one which tags anything,
\be
  \Enb^{\Hc}(\vn)\ket{X}=\frac{\nbar\cdot p_\Hc}{2}\,\delta^{(2)}(\vn-\hat p_\Hc)\ket{X},
  \qquad
  \Enb (\vn)\ket{X}=\sum_{i\in X}\frac{\nbar\cdot p_i}{2}\,
  \delta^{(2)}(\vn-\hat p_i)\ket{X},
\label{eq:taggeddetector}
\ee
where $\Hc$ denotes the identified quarkonium particle. The fragmenting energy
correlator (FEC) for a light-cone momentum fraction is defined as \cite{Zhu:2025qkx}
\begin{align}
 \Dc^{\Hc}_{q}\big(y,\zhat;\mu\big)
  &=\frac{(2\pi)^{3-2\epsilon}}{2N_c}\int \dd\Omega_1\int \dd\Omega_2\;
    \frac{4}{(\nbar\cdot p)^2}\;
    \Tr\Big[\bra{0}\,\nbs\,\chi_n(0)\,
    \Enb^{\Hc}(\vn_1)\,\Enb (\vn_2)\;
    \delta\!\Big(\zhat-\big|\vwh_1-\vwh_2\big|^2\Big)\notag\\
  &\qquad\qquad\times\delta^{(d-2)}\big(\hat P_\perp\big)\,
    \delta\big(p^--\hat P^-\big)\,
    \delta\!\Big(y-\frac{\hat P^-_{\Hc,n}}{p^-}\Big)\,
    \bar\chi_n(0)\ket{0}\Big],
\label{eq:FEC}
\end{align}
where we have written the definition in terms of the boost invariant angle $\zhat = (p^-/Q)^2z$, $y = p^-_{\cal H}/p^-$ and $w_i$ are defined in Appendix \ref{app:stereo}. The $\hat P^-_{\Hc,n}$ projects the light-cone momentum of the identified hadron and $\hat P^-,\hat P_\perp$ project the
total light-cone and transverse momentum of the collinear state. The factor $4/(\nbar\cdot p)^2$ makes the energy weight dimensionless and homogeneous.

Inserting a complete set of states and carrying out the detector integrals with
Eq.~\eqref{eq:deltachart} gives the representation
\begin{align}
  \Dc^{\Hc}_{q}\big(y,\zhat\big)
 & =\frac{1}{4yN_c}\sum_X\sum_{i\in X,{\cal H}}\;x_\Hc\,x_i\;
   \delta\!\left(\zhat-\big|\vwh_\Hc-\vwh_i\big|^2\right) \notag\\
   &\qquad\qquad\times\Tr\Big[\bra{0}\,\nbs\,\chi_n(0)\,\delta\big(p^--\hat P^-\big)
   \ket{\Hc X}\bra{\Hc X}\,\bar\chi_n(0)\ket{0}\Big],
\label{eq:FECstates}
\end{align}
where note the FEC definition allows for self-correlations with the sum over $i\in X,\Hc$. At leading power the energy equals $x_\Hc x_i\approx E_\Hc E_i/E_{\rm tot}^2$.

FECs satisfy the following completeness relation when summing over identified hadrons and integrating over the particle momentum fractions,
\be
  \sum_h\int_0^1\dd y\;\Dc^{h}_i(y,\zhat;\mu)=J_i(\zhat;\mu),
\label{eq:sumrule}
\ee
where $J_i$ is the collinear EEC jet function of Ref.~\cite{Dixon:2019uzg}. Note that no explicit factor of $y$ appears in Eq.~\eqref{eq:sumrule}, in contrast to the fragmenting jet function conventions of Refs.~\cite{Procura:2009vm,Jain:2011xz}.

As a side note, the QEC as defined in Ref.~\cite{Chen:2024bpj} measures the angle in the $\Hc$
rest frame. In our convention, Eq.~\eqref{eq:FEC} instead weights both legs and measures the angle in the
collinear sector.
The two can be related by the boost to the helicity frame.

\section{Fragmenting energy correlators for quarkonia}
\label{sec:fec}

\subsection{Factorization for $e^+e^-\to\Hc+X$}
\label{sec:factorization}

Consider the two-point QEC for an S-wave vector quarkonium particle, $\Hc$, produced via $e^+e^-$ annihilation,
\be
  \frac{d\sigma^{EEC}_{\Hc}}{dz}=\frac{1}{\sigma}\sum_X\int \dd\sigma_{e^+e^-\to \Hc X}
  \sum_{i\in X,\Hc}\frac{E_\Hc E_i}{Q^2}\,
  \delta\!\left(z-\frac{1-\cos\theta_{\Hc i}}{2}\right).
\ee
Here, our definition normalizes the energy by the momentum transfer, $Q$, instead of the quarkonium mass used in other definitions of the QEC \cite{Chen:2024bpj}. Our normalization is more suitable for processes with large momentum transfers. For $Q\gg M_\Hc$, the quarkonium is primarily produced via the fragmentation of a highly energetic parton into the observed quarkonium final state. In the collinear limit, where $z\ll1$, the cross section factorizes into the same inclusive hard function
$H_i$ that governs single-inclusive hadron production \cite{Dixon:2019uzg,Chen:2020vvp, Zhu:2025qkx} and the FEC at leading power in $\lambda$,
\be
  \frac{\dd \Sigma_\Hc}{\dd z}
  =\frac14\sum_i\int_0^1 \dd x\;x^4\,H_i\!\left(x,\frac{Q^2}{\mu^2},\mu\right)
   \Dc_i\big(x^2z;\mu\big),
   \qquad
   \Dc_i(\zhat;\mu)\equiv\int_0^1\dd y\;\Dc^{\Hc}_i(y,\zhat;\mu).
\label{eq:factorization}
\ee

If we keep the quarkonium energy fraction $y_\Hc=2E_\Hc/Q$ the unintegrated factorization is modified to \cite{Zhu:2025qkx}

\be
  \frac{\dd^2 \Sigma_\Hc}{\dd y_\Hc\,\dd z}
  =\frac14\sum_i\int_{y_\Hc}^1 \dd x\;x^3\,H_i\!\left(x,\frac{Q^2}{\mu^2},\mu\right)
   \Dc^{\Hc}_i\!\left(\frac{y_\Hc}{x},x^2z;\mu\right).
\label{eq:factorization2}
\ee
At Born level only the quarks contribute so $H_{i}^{(0)}(x)=\sigma_i/\sigma_{tot}\delta(1-x)$ with $i$ running over quarks and antiquarks separately. Higher order corrections to the hard function can be found in Refs. \cite{Baikov:2009bg, He:2025hin}.

As described in Sec. \ref{sec:pc}, the collinear limit of the QEC can be further organized into different regions based on different hierarchies of scales. In regions (i) and (ii), the FEC will eventually be matched onto the LDMEs, which means these regions are excellent for constraining these non-perturbative parameters of NRQCD. However, in each region the angular dependence between the quarkonium and the surrounding radiation is generated via fundamentally different mechanisms and hence the calculation of the FEC will be different under each hierarchy. 

In region (i), the angular dependence comes from the traditional splitting kernel of QCD such that the FEC will be matched onto the collinear quarkonium fragmentation functions at the scale $Q\sqrt{\zhat}$. From here, the FFs will be evolved down to the scale $\mu \sim 2m_Q$ and matched onto the LDMEs of NRQCD. 
\begin{equation}
  {\rm (i)}~~:~~  \Dc^{\Hc}_i(y,\zhat;\mu\sim Q\sqrt{\zhat}) = \sum_j \int_y^1  dw~ C_{ij}\bigg(\frac{y}{w},\zhat;\mu\bigg) D_{j\to {\cal H}}(w).
\end{equation}
In this case, the angular dependence is similar to that of the usual EEC.  

In region (ii) when $Q\sqrt{\zhat} \sim  2m_Q$, the angular dependence is generated at the NRQCD matching scale. In this case, the FEC should be evolved all the way down to the scale $2m_Q$, where the angular dependence can be directly calculated by matching onto the LDMEs.
\begin{equation}
  {\rm (ii)}~~:~~  \Dc^{\Hc}_i(y,\zhat;\mu\sim 2m_Q) = \sum_n{\cal D}_{i\to Q\bar{Q}(n)}(y,\zhat;\mu)\braket{\mathcal{O}^{\Hc}(n)}.
\end{equation}
We consider both scenarios in the sections that follow.

Before proceeding further, we note that the NRQCD velocity counting allows us to quickly determine the dominant production mechanisms in $e^+e^- \to {\cal H}+X$. A necessary step in the production of the state ${\cal H}$ is first the production of a $Q\bar{Q}$ pair. For quark fragmentation the first diagrams for this process start at $\alpha_s^2(M_{\cal H})$. Heavy quark fragmentation can produce a color-singlet configuration at this order, while light quark fragmentation produces a color-octet $Q\bar{Q}$. Therefore, we find that the different FECs will scale as 
\be
  \Dc_{Q\to\Hc}\sim \as^2(2m_Q)\,\Otsosing \sim \as^2 v^3 ,
  \qquad
  \Dc_{q\to\Hc}\sim \as^2(2m_Q)\,\Otsooct \sim \as^2 v^7 ,
\ee
such that light-quark fragmentation is suppressed by $v^4$. Therefore $Q\to {\cal H}$ fragmentation dominates in $e^+e^-$ and we neglect the light quark fragmenation mechanisms. 

Direct gluon fragmentation in the cross-section factorization is severely suppressed at the the hard scale by $\alpha_s(Q)\ll 1$ with respect to quark fragmentation, but it can be generated during the perturbative evolution of the FEC as well. We cannot neglect it's contribution since, in the NRQCD matching, the gluon FEC is leading in $\alpha_s(2m_Q)$, even though it also matches onto $\Otsooct$. It scales as
\be
  \Dc_{g\to\Hc}\sim \as(2m_Q)\,\Otsooct \sim \as v^7 .
\ee
This means that it is only suppressed by $v^4/\alpha_s(2m_Q) \sim v^2$ with respect to the color-singlet mechanism. For charmonium especially, this is not a serious suppression.

In other processes, such as hadroproduction of quarkonium, the heavy-quark fragmentation mechanism does not always dominate. Therefore, a full inclusion of the color-octet mechanisms should be considered when studying QECs in other processes \cite{Ee:2026cml}.

\subsection{Matching the FEC onto NRQCD}
\label{sec: FEC calc}

\subsubsection{Region (i)}

\begin{figure}
    \centering
\includegraphics[width = .9\linewidth]{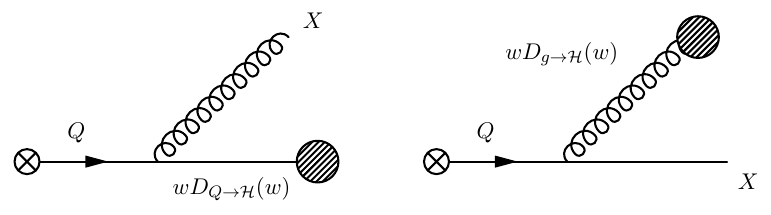}
    \caption{Demonstration of how the single parton splittings match onto the $w$ weighted moment of the fragmentation functions in the region (i) calculation.}
    \label{fig: parton splittings}
\end{figure}

In region (i), where $Q\sqrt{\zhat} \gg 2m_Q$, the angle between the quarkonium and the surrounding radiation is generated from splittings during DGLAP evolution such that the QEC is essentially measuring the collinear partons themselves. One of partons in this splitting will go on to hadronize to the final state quarkonium, so the energy of the quarkonium particle can be related to the parton's energy by $E_{\Hc} = wE_j$. This informs us that the FEC should be matched onto $w$ weighted moment of collinear fragmentation functions, where the matching coefficients can be determined by taking partonic final states in the FEC. An illustration of the $Q\to Qg$ process matched onto the fragmentation functions is shown in Fig. \ref{fig: parton splittings}.

The matching prescription for the unintegrated FEC in region (i) is given by 
\begin{equation}
  {\cal D}^{\Hc}_i(y,\zhat;\mu) =  \sum_{j}\int_y^1 \frac{dw}{w}~C_{ij}\bigg(\frac{y}{w},\zhat;\mu, \mu_Q\bigg) \bigg[w D_{j\to {\cal H}}(w;\mu_Q)\bigg].
\label{eq: region i matching}
\end{equation}
In Eq. \ref{eq: region i matching}, we introduce the additional matching scale $\mu_Q$ which differs from the hard-collinear factorization scale, $\mu$, that appears in the cross section in Eq. (\ref{eq:factorization}). This additional scale appears from regulating the IR when matching onto the fragmentation functions. The $\mu_Q$ dependence of the coefficients and the fragmentation functions must cancel so that the total FEC is independent of $\mu_Q$. The $\mu_Q$ dependence will introduce a distinct RG evolution that the coefficients and fragmentation function must obey. Note, this prescription is slightly different than what is done in Ref. \cite{Zhu:2025qkx}, where $\mu_Q$ is set equal to $\mu$ such that the $\mu$ RG equation of the coefficients is designed to account for the flow of the UV and the IR simultaneously. Therefore our matching coefficients will not agree because our logarithms are separated into UV and IR logs. One advantage of this approach is that it becomes clear to see which logarithms are being resummed when solving the UV and IR RG equations. 

The matching calculation is similar to the one loop calculation of the EEC jet function for massless partons \cite{Dixon:2019uzg}, since $Q\sqrt{\zhat} \gg m_Q$. Although the heavy flavor fragmentation function dominates in the NRQCD power counting, we include the gluon fragmentation mechanism as well, since it's importance will be enhanced due to mixing during evolution. Also, even though the light quark to quarkonium fragmentation functions are set to zero at the lower boundary of the IR evolution, when $\mu_Q \sim 2m_Q$ (due to NRQCD power-suppression), mixing during the evolution of both the FECs and the collinear FFs will generate non-zero contributions from the light flavor matching coefficients. For clarity, we break up the FEC matching into the valence heavy quark fragmentation component, all other non-valence quark flavors, and the gluons so that we work in a flavor basis where the parton sum runs over $i,j \in \{ Q, q, g\}.$ 

To illustrate the procedure of the matching calculation, we compute the matching coefficient, $C_{QQ}$ by choosing a valence heavy quark final state in both the FEC and the fragmentation function. Computing the FEC perturbatively, we find at NLO
\begin{equation}
\begin{aligned}
    \Dc^Q_Q(y,\zhat;\mu,\mu_Q) =& \delta(\zhat)\bigg[\delta(1-y)+\frac{\alpha_s(\mu)}{2\pi}\bigg(y^2P_{qq}(y)\bigg\{\frac{1}{\epsilon_{UV}} - \frac{1}{\epsilon_{IR}}\\
    &-\log\frac{Q^2y^2(1-y)^2}{\mu^2}+\log\frac{Q^2y^2(1-y)^2}{\mu_Q^2}\bigg\}+y(1-y)P_{qq}(y)\bigg\{-\frac{1}{\epsilon_{IR}}
    \\
    &+\log\frac{Q^2y^2(1-y)^2}{\mu_Q^2}\bigg\}+C_Fy(1-y)^2\bigg)\bigg]+\frac{\alpha_s(\mu)}{2\pi}C_F\frac{y(1+y^2)}{\zhat_+}+{\cal O}(\alpha_s^2)
\label{eq: FEC one loop}
\end{aligned}
\end{equation}
where
\begin{equation}
    P_{qq}(x) = C_F\bigg(\frac{1+x^2}{(1-x)_+} +\frac{3}{2}\delta(1-x)\bigg).
\end{equation}
Collecting the poles, we see that the total $1/{\epsilon_{IR}}$ piece of the FEC is given by, 
\begin{equation}
    -\frac{\alpha_s(\mu)}{2\pi}yP_{qq}(y)\frac{1}{\epsilon_{IR}}.
\end{equation}
Comparing with the standard result for the one loop calculation of the fragmentation function
\begin{equation}
    yD_{Q\to Q}(y) = y\delta(1-y)-\frac{\alpha_s(\mu)}{2\pi}\frac{1}{\epsilon_{IR}} y P_{qq}(y)+{\cal O}(\alpha_s^2)
\label{eq: FF one loop}
\end{equation}
we see that the IR poles cancel exactly, as they must. Likewise, we find the total UV pole to be proportional to the $y^2$ weighted splitting function which, as we will see in the following section, is critical for the RG consistency of the FEC. As a final comment, if we had set $\mu = \mu_Q$, then the UV and IR logs on the second line would have canceled. After subtracting the IR poles and renormalization, we find that the $C_{QQ}$ matching coefficient is,
\begin{equation}
\begin{aligned}
    C_{QQ}(y,
    \zhat;\mu,\mu_Q)  = & \delta(\zhat)\delta(1-y)+\frac{\alpha_s(\mu)}{2\pi}\bigg[\bigg(yP_{qq}(y)\log\frac{Q^2y^2(1-y)^2}{\mu_Q^2}\\
    &-y^2P_{qq}(y)\log\frac{Q^2y^2(1-y)^2}{\mu^2}+C_Fy(1-y)^2\bigg)\delta(\zhat)+C_F\frac{y(1+y^2)}{\zhat_+}\bigg]\\
\end{aligned}
\label{eq: CQQ}
\end{equation}
Repeating this prescription for the $n_f-1$ non-valence quark coefficients and the gluon coefficients, we find the renormalized matching coefficients to be,
\begin{equation}
\begin{aligned}
    C_{Qq}(y,
    \zhat;\mu,\mu_Q)  =&0,\\
    C_{Qg}(y,\zhat;\mu,\mu_Q) =& \frac{\alpha_s(\mu)}{2\pi}\bigg[\bigg(yP_{qg}(y)\log\frac{Q^2y^2(1-y)^2}{\mu_Q^2}\\
    &-y^2P_{qg}(y)\log\frac{Q^2y^2(1-y)^2}{\mu^2}+C_F(1-y)y^2\bigg)\delta(\zhat)
    +C_F\frac{(1+(1-y)^2)(1-y)}{\zhat_+} \bigg],\\
    C_{qQ}(y,
    \zhat;\mu,\mu_Q)  = & 0,\\
 C_{qq}(y,
    \hat{z};\mu,\mu_Q)  = & \delta(\zhat)\delta(1-y)+\frac{\alpha_s(\mu)}{2\pi}\bigg[\bigg(yP_{qq}(y)\log\frac{Q^2y^2(1-y)^2}{\mu_Q^2}\\
    &-y^2P_{qq}(y)\log\frac{Q^2y^2(1-y)^2}{\mu^2}+C_Fy(1-y)^2\bigg)\delta(\zhat)+C_F\frac{y(1+y^2)}{\zhat_+}\bigg]\\
    C_{qg}(y,\zhat;\mu,\mu_Q) =&\frac{\alpha_s(\mu)}{2\pi}\bigg[\bigg(yP_{qg}(y)\log\frac{Q^2y^2(1-y)^2}{\mu_Q^2}\\
    &-y^2P_{qg}(y)\log\frac{Q^2y^2(1-y)^2}{\mu^2}+C_F(1-y)y^2\bigg)\delta(\zhat)
    +C_F\frac{(1+(1-y)^2)(1-y)}{\zhat_+} \bigg]\\
    C_{gQ}(y,\zhat;\mu,\mu_Q) =& \frac{\alpha_s(\mu)}{\pi}\bigg[\bigg(yP_{gq}(y)\log\frac{Q^2y^2(1-y)^2}{\mu_{Q}^2}-y^2P_{gq}(y)\log\frac{Q^2y^2(1-y)^2}{\mu^2}\\
    &+ 2T_F(1-y)^2y^2\bigg)\delta(\zhat)+T_F\frac{(1-y)y(1-2(1-y)y)}{\zhat_+} \bigg]\\
     C_{gq}(y,\zhat;\mu,\mu_Q) =& \frac{\alpha_s(\mu)}{\pi}(n_f-1)\bigg[\bigg(yP_{gq}(y)\log\frac{Q^2y^2(1-y)^2}{\mu_{Q}^2}-y^2P_{gq}(y)\log\frac{Q^2y^2(1-y)^2}{\mu^2}\\
    &+ 2T_F(1-y)^2y^2\bigg)\delta(\zhat)+T_F\frac{(1-y)y(1-2(1-y)y)}{\zhat_+} \bigg]\\
     C_{gg}(y,
    \zhat;\mu,\mu_Q)  = & \delta(\zhat)\delta(1-y)+\frac{\alpha_s(\mu)}{2\pi}\bigg[\bigg(yP_{gg}(y)\log\frac{Q^2y^2(1-y)^2}{\mu_Q^2}\\
    &-y^2P_{gg}(y)\log\frac{Q^2y^2(1-y)^2}{\mu^2}\bigg)\delta(\zhat)+2C_A\frac{(1-y+y^2)^2}{\zhat_+}\bigg].
\end{aligned}
\label{eq: Cijs}
\end{equation}
In the diagonal coefficients the logarithms multiplying $P_{qq}$ and $P_{gg}$ are to be read
in the combination $yP_{ii}\log\frac{X}{\mu_Q^2}-y^2P_{ii}\log\frac{X}{\mu^2}
=y(1-y)P_{ii}\log\frac{X}{\mu_Q^2}+y^2P_{ii}\log\frac{\mu^2}{\mu_Q^2}$, with $X=Q^2y^2(1-y)^2$,
in which the factor $(1-y)$ removes the $\delta(1-y)$ and plus-prescription terms that would
otherwise multiply $\log(1-y)$.
The remaining one loop splitting functions are given by
\begin{equation}
\begin{aligned}
    P_{qg}(y) = &C_F\bigg(\frac{1+(1-y)^2}{y}\bigg)\\
    P_{gq}(y) = &T_F\bigg(y^2 +(1-y)^2\bigg)\\
    P_{gg}(y) = & 2C_A\bigg(\frac{y}{(1-y)_+ } +\frac{1-y}{y}+y(1-y)\bigg) + \frac{\beta_0}{2} \delta(1-y)
\end{aligned}
\end{equation}
the renormalization matrix is given by,
\begin{equation}
    Z(y;\mu) = \mathbf{1}_{3\times 3}\delta(1-y) - \frac{\alpha_s(\mu)}{2\pi} y^2\hat{P}_T(y)\frac{1}{\epsilon_{UV}}
\label{eq: Z}
\end{equation}
where the splitting matrix for the distinct valence and non-valence contributions is 
\begin{equation}
    \hat{P}_T(y) = \begin{pmatrix}
        P_{qq} & 0 & P_{qg}\\
        0 & P_{qq} & P_{qg}\\
        2P_{gq}&2(n_f-1)P_{gq} & P_{gg}
    \end{pmatrix},
\end{equation}
such that the renormalized coefficients are related to the bare coefficients by $C = Z\otimes C^{(0)}$. We have checked that, upon setting $\mu = \mu_Q$ and accounting for different conventions, our matching coefficients agree exactly with those found in Ref. \cite{Zhu:2025qkx}.

Structurally, observe that the $1/{\hat{z}_+}$ term in each $C_{ij}$ coefficient is proportional to $y(1-y)P_{ij}$. Defining the logarithm distributions,
\begin{equation}
    {\cal L}_n (x) = \bigg[\frac{\theta(x)\log^n(x)}{x}\bigg]_+
\end{equation}
and using the rescaling identity for plus function, 
\begin{equation}
    a\bigg(\frac{1}{ax}\bigg)_+ =\frac{1}{x_+} +\log(a)\delta(x)
\end{equation}
we can combine the $1/{\hat{z}_+}$ with the IR and UV logs to get 
\begin{equation}
\begin{aligned}
    &y(1-y)P_{ij}(y)\frac{1}{\zhat_+} + \bigg(yP_{ij}(y)\log\frac{Q^2y^2(1-y)^2}{\mu_Q^2}-y^2P_{ij}(y)\log\frac{Q^2y^2(1-y)^2}{\mu^2} \bigg)\delta(\zhat)\\
    &= yP_{ij}(y)\frac{Q^2y^2(1-y)^2}{\mu_Q^2}{\cal L}_0\bigg(\frac{Q^2\zhat y^2(1-y)^2}{\mu_Q^2}\bigg)-y^2P_{ij}(y)\frac{Q^2y^2(1-y)^2}{\mu^2}{\cal L}_0\bigg(\frac{Q^2\zhat y^2(1-y)^2}{\mu^2}\bigg)
\end{aligned}
\end{equation}
demonstrating that  
the logarithms are minimized at $\mu=\mu_Q=Q\sqrt{\hat z}\,y(1-y)$.
Because a $y$-dependent scale does not commute with the convolutions in $y$, we take $\mu\sim\mu_Q\sim Q\sqrt{\hat z}$ in the matching and keep the remaining $\log y^2(1-y)^2$ in the coefficients.

For the $y-$integrated FEC, the matching simplifies considerably. In this case, the convolution becomes a product and the integrated FEC matches directly onto the $N=2$ moment of the fragmentation function
\begin{equation}
  \Dc^\Hc_i(\zhat;\mu,\mu_Q) = \sum_j {\cal C}_{ij}(\zhat,
   \mu,\mu_Q) D_{j\to {\cal H}}^{(2)}(\mu_Q).
\label{eq: moment matching}
\end{equation}
where the $N$-th moments of the fragmentation functions are denoted by
\begin{equation}
    D^{(N)}_{i\to {\cal H}} = \int dyy^{N-1} D_{i\to {\cal H}}(y)
\end{equation}
and the matching coefficients can be determined by integrating over Eqs. (\ref{eq: CQQ}) and (\ref{eq: Cijs}) with ${\cal C}_{ij} = \int dy C_{ij}(y)$. We present the integrated matching coefficients in Appendix \ref{app: integrated coefficients}.

The quarkonium fragmentation functions can be evaluated directly at the scale $\mu_Q\sim 2m_Q$ by matching onto NRQCD. As described above, the color singlet is the dominant channel here and this matching was first performed in Ref. \cite{Braaten:1993mp}. We quote the result here
\begin{equation}
    D_{Q\to {\cal H}}(w, \mu_Q \sim 2m_Q) =\frac{128}{243}\,\as^2(2m_Q)\,\frac{\Otsosing}{(2m_Q)^3}\,
  \frac{w(1-w)^2\left(16-32w+72w^2-32w^3+5w^4\right)}{(2-w)^6} \,.
\label{eq: HQ FF}
\end{equation}
Similarly, the leading gluon fragmentation function is given by the delta function at the NRQCD matching scale \cite{Braaten:1994vv},
\begin{equation}
    D_{g\to {\cal H}}(y,;
    \mu_Q\sim2m_Q) = \frac{\alpha_s(2m_Q)\pi}{24m_Q^3}\delta(1-y)\Otsooct.
\label{eq: gluon FF}
\end{equation}
To use these expressions in the FEC matching, they should either be evolved to the natural scale of the jet function, $\mu_Q \sim Q\sqrt{\zhat}$, at which point they can be simply plugged into the matching of Eq. (\ref{eq: region i matching}), or the coefficients should be evolved according to their $\mu_Q$ RG equations down to the NRQCD matching scale of $\mu_Q \sim 2m_Q$. In either case, the IR evolution has the effect of resumming large logarithms of $Q\sqrt{\zhat} /(2m_Q)$. 

\subsubsection{Region (ii)}

\begin{figure}
    \centering
\includegraphics[width = .9\linewidth]{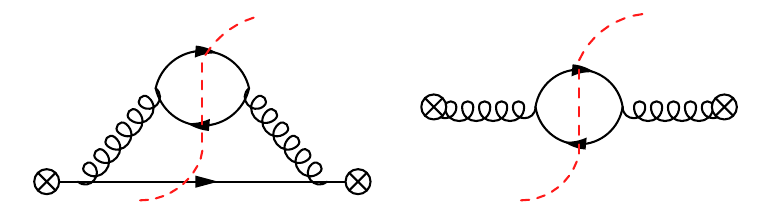}
    \caption{Feynman diagrams for the leading heavy quark and gluon FECs for the region (ii) matching onto NRQCD.}
    \label{fig: Feynman}
\end{figure}

In region (ii), where $Q\sqrt{\zhat} \sim 2m_Q$, the angular dependence of the FEC is calculated directly in the matching onto NRQCD. The two mechanisms we consider are heavy-quark fragmentation and gluon fragmentation. In heavy quark fragmentation to a quarkonium state, an off-shell heavy quark (that is the same flavor as the valence $Q\bar{Q}$ for the quarkonium) emits a gluon of virtuality $\sim M_\Hc^2+Q^2\zhat$ which subsequently splits into a $Q\bar Q$ pair. This amplitude is then projected onto a
${}^3S_1^{[1]}$ state. For gluon fragmentation at leading order, the gluon splits directly into a $^3S_1^{[8]}~~ Q\bar Q$. Both of these processes are depicted in Fig. \ref{fig: Feynman}.  

Beginning with heavy quark fragmentation, at the order we work in $\alpha_s,$ the final state for the FEC contains exactly two particles, the quarkonium with momentum fraction $y$ and a remaining heavy quark with
fraction $1-y$. Their relative transverse momentum $k_\perp$ is fixed by the virtuality,
\be
  s=\frac{M_{\cal H}^2}{y}+\frac{m_Q^2}{1-y} +\frac{k_\perp^2}{y(1-y)},
\label{eq:sofk}
\ee
with $M_{\cal H}=2m_Q$ up to relativistic corrections. From Eq.~\eqref{eq:zhat} we know that the relative transverse momentum in a two particle system can be replaced with $\zhat$
\be
  k_\perp^2=\zhat\,Q^2y^2(1-y)^2 .
\label{eq:szhat}
\ee
At a finite angle, the NRQCD matching for the FEC can be identified with 
\be
  {\cal D}^{\cal H}_{Q}(y,\zhat)
  =Q^2y^2(1-y)^2\,D_{Q\to{\cal H}}\big(y,s(y,\zhat)\big)
\label{eq:GLO}
\ee
where $D_{Q\to{\cal H}}(y,s)$ is the perturbative fragmentation function differential in $s$, given in Ref.~\cite{Braaten:1993mp}:
\begin{align}
 D_{Q\to\Hc}(y,s)
&=
\frac{16\as^2(\mu) \Otsosing}{243 m_Q}\,
\frac{\theta\big(s-\frac{(1-y)M_{\cal H}^2+ym_Q^2}{y(1-y)} \big)}{(s-m_Q^2)^4}\,
\Bigg[
\left(s^2-2m_Q^2s-47m_Q^4\right)
\nonumber\\ &-y(s-m_Q^2)(s-9m_Q^2)
+\frac{4y(1-y)}{2-y}\,s(s-m_Q^2)
-4\,\frac{8-7y-5y^2}{2-y}\,
m_Q^2(s-m_Q^2)
\nonumber\\ &+\frac{12y^2(1-y)}{(2-y)^2}
(s-m_Q^2)^2
\Bigg].
\label{eq:BCYs}
\end{align}

When both energy weights are placed on the $Q\bar{Q}$, we also get contributions from the contact term which contributes at $\zhat =0$,
\begin{equation}
    {\cal D }^{\cal H}_{Q,C}(w,\zhat;\mu) = w^2\frac{128}{243}\,\as^2(\mu)\,\frac{\Otsosing}{(2m_Q)^3}\,
  \frac{w(1-w)^2\left(16-32w+72w^2-32w^3+5w^4\right)}{(2-w)^6}\delta(\zhat).
\end{equation}

For the gluon FEC in region (ii), the result matches onto the $^3S_1^{[8]}$ LDME at leading order in $\alpha_s$. There are no splittings in this contribution so the result is a pure contact term and the result is proportional to delta functions in $1-y$ and $\zhat$,
\begin{equation}
    \Dc^{\cal H}_{g}(y,\zhat) = \frac{\alpha_s(\mu)\pi}{24m_Q^3}y^2\delta(1-y)\delta(\zhat)\Otsooct.
\end{equation}
Both the charm and gluon contact terms will not contribute to our numerical analysis since they appear at $\zhat = 0$. Evolution in region (ii) will not change this since we use a fixed scale at the lower boundary condition in the RGE, $\mu_0 \sim 2m_Q$. This point will be elaborated on in the next section.

Interestingly, Eq. ~\eqref{eq:GLO} has two distinct behaviors representing the competing effects between the two scales living in the FEC, $Q\sqrt{\zhat}$ and $2m_Q$. When $Q\sqrt{\zhat} \gtrsim  2m_Q $ the radiation off the heavy quark pair is unrestricted and the FEC falls as $1/\zhat^2$. However, when the collinear scale becomes parametrically similar to the heavy quark masses, the radiation off the heavy quark pair is suppressed giving rise to the dead-cone effect \cite{Craft:2022kdo}. As the angle shrinks below $2m_Q$, the radiation only gets more restricted and thus the QEC cross section cannot grow anymore. This dead-cone effect is clearly visible for small angles, as we will see in the next section.

As a final comment, we find that the $Q\sqrt{\zhat} \gg  2m_Q $ limit of region (ii) produces a distinct scaling of $1/\zhat^2$ from region (i) which scales as $1/\zhat$. One might be surprised at the apparent mismatch between the two regions. However, we note that the production mechanisms in regions (i) and (ii) are fundamentally different. In region (i), the angular dependence is generated due to single parton splittings, like $Q\to Q+g$, In region (ii) the angular dependence comes from the production of the heavy $Q\bar{Q}$ which, for the color singlet channel, is governed by the double partonic splitting process $Q\to g^*+Q\to Q\bar{Q} +Q$. If we looked at the same splitting process in region (i), we would find that the color singlet channel matches onto double parton fragmentation functions, which are power suppressed by $M_{\cal H}^2/k_\perp^2 \sim M_{\cal H}^2/(Q^2\zhat)\ll 1$ with respect to the single parton FFs we have considered \cite{Kang:2011mg,Lee:2021oqr,Fleming:2012wy,Fleming:2013qu}. It is for this reason, that terms scaling as $1/\zhat^2$ do not appear in our analysis of region (i). If one considered color singlet $Q\bar{Q}$ pairs generated directly at the scale $Q\sqrt{\zhat}$, then this tension in the angular scaling would be resolved. Interestingly, this argument suggests that region (ii) is probing a double parton fragmentation-like process, which dominates as the angle shrinks. This is not a surprise however, as it was shown that the LDMEs and DPFFs are intimately related at the NRQCD matching scale, $2m_Q$ \cite{Fleming:2012wy,Fleming:2013qu}. The importance of double parton fragmentation functions at low transverse momentum scales has long been known for traditional observables like quarkonium production in $p+p$ collisions \cite{Kang:2011mg,Lee:2021oqr,Fleming:2012wy,Fleming:2013qu}.

\subsection{Renormalization Group Evolution}
\label{sec: RG evolution}

In both regions (i) and (ii), the $\mu$ dependence for the FEC can be determined by solving it's renormalization group equations. In practice, the RG evolution is most straightforward to perform using the cumulant of the FEC, defined as 
\begin{equation}
    \Phi^{\cal H}_i(y,\zhat;\mu) = \int_{0^-}^{\zhat} ~dz' {\cal D}_i^{\cal H}(y,z';\mu)
\end{equation}
which can be related to the original FEC definition by taking a derivative, $d\Phi/d\zhat ={\cal D}. $ The cumulant is preferred for the evolution because it transforms $1/\zhat \to \log(\zhat)$ such that its evolution will re-sum these logs. Additionally, when using a dynamical scale like $\mu \sim Q\sqrt{\zhat}$, the contact terms (terms proportional to $\delta(\zhat) $ in ${\cal D}$) can contribute even away from the endpoint at $\zhat =0$. Using the cumulant definition keeps track of these contributions more easily.  

For the FEC cumulant sensitive to the quarkonium momentum fraction, the RG equation is dictated by  
\begin{equation}
  \mu^2\frac{\dd}{\dd\mu^2}\,\Phi_i(y,\zhat;\mu)
  =\frac{\as(\mu)}{2\pi}\sum_j\int_y^1dw ~wP_{T,ij}(w)\;
   \Phi_j\!\left(\frac{y}{w},\,w^2\zhat;\mu\right).
\label{eq:rge}
\end{equation}
This equation is required for the RG consistency of the factorization theorem in Eq. (\ref{eq:factorization}), since the hard function obeys the usual DGLAP evolution. Interestingly, however, the $\mu$-evolution as derived from the region (i) matching, which is dictated by the renormalization constants in Eq. (\ref{eq: Z}), agrees exactly with the form required by RG consistency. This is a nice check on our calculation. It is best to solve the $\mu$-evolution in Eq. (\ref{eq:rge}) numerically, either with an inverse Mellin-transformation or with other techniques like a Runge-Kutta method. 

In region (i), Eq. (\ref{eq:rge}) is used to evolve the FEC from the scale of the hard collision, $\mu \sim Q$ to the matching scale $\mu_0 \sim Q\sqrt{\zhat}$. Since the evolution is performed on the cumulant, this resums logs of $Q^2\zhat /Q^2\equiv \zhat$ which become particularly large in the collinear limit. At the lower boundary of this evolution, $\mu_0$, the matching condition for region (i) in the FEC, given by Eq. (\ref{eq: moment matching}), is applied. In region (ii), the FEC is evolved from $\mu \sim Q$ directly to the NRQCD matching scale, $\mu_0 \sim 2m_Q$. This resums logs of $Q^2/(2m_Q)^2$ which appear when studying quarkonium fragmentation \cite{Bodwin:2014gia}. Using a fixed scale for the lower boundary of the region (ii) evolution means that the contact terms will not contribute when differentiating the cumulant to return to the differential FEC. This is a key difference from the region (i) evolution.

The matching in region (i) can be thought of as an additional factorization which leads to an IR evolution for the matching coefficients and the fragmentation functions. At fixed momentum fraction, the coefficients and the momentum weighted fragmentation functions run opposite in $\mu_Q$,
\begin{equation}
\begin{aligned}
    &\mu_Q^2\frac{d}{d\mu^2_Q}C_{ij}(y,\zhat;\mu,\mu_Q) = -\frac{\alpha_s}{2\pi}\sum_{k}\int_y^1dw \, C_{ik}\bigg(\frac{y}{w},\zhat;\mu,\mu_Q\bigg) P_{T,kj}(w) ,\\
    &\mu_Q^2\frac{d}{d\mu^2_Q}\bigg(yD_i(y;\mu_Q)\bigg) = \frac{\alpha_s}{2\pi}\sum_j\int_y^1dw \, \frac{y}{w}P_{T,ij}(w)D_{j\to {\cal H}}\bigg(\frac{y}{w};\mu_Q\bigg)
\end{aligned}
\end{equation}
such that the total region (i) FEC is $\mu_Q$ independent according to RG consistency. The $\mu_Q$ evolution can be used to run the fragmentation functions down to the scale $\mu_Q\sim 2m_Q$ where they are evaluated by matching onto NRQCD in Eqs. (\ref{eq: HQ FF}) and (\ref{eq: gluon FF}). This additional evolution resums logarithms of $Q^2\zhat /(2m_Q)^2$, which are large in region (i) where $Q^2\zhat  \gg 4m_Q^2$.

For the integrated FEC cumulant, the evolution equations simplify. The $\mu$ RG equation for the integrated FEC is the same as the inclusive EEC jet function RG \cite{Dixon:2019uzg} and is governed by timelike splitting functions,
\begin{equation}
    \mu^2 \frac{d}{d\mu^2} \Phi_i(\hat{z},\mu) = \frac{\alpha_s}{2\pi} \sum_{j}\int dy ~y^2 \hat{P}_{T,ij}(y, \mu) \Phi_j(y^2\hat{z},\mu).
\label{eq: phi RG}
\end{equation}
In region (i) the evolution simplifies further because $y$ can be set to one in the argument of the fragmenting energy correlator at LL \cite{Dixon:2019uzg}, turning the renormalization multiplicative. Using $\gamma_T(N) = -\int dy ~y^{N-1} P_T$, the region (i) solution becomes dependent on the $N=3$ anomalous dimension
\be
  \gamma_T^{(0)}(N=3)=
  \begin{pmatrix}
  \dfrac{25}{12}C_F & 0 & -\dfrac{7}{12}C_F\\[8pt]
  0 & \dfrac{25}{12}C_F & -\dfrac{7}{12}C_F\\~ -\dfrac{7}{15}T_F &~ -\dfrac{7}{15}T_F (n_f-1)&~\dfrac{14}{10}C_A+\dfrac23 n_f T_F
  \end{pmatrix},
\label{eq:gammamatrix}
\ee
so that the leading-log solution of  Eq. (\ref{eq: phi RG}) is
\begin{equation}
  \vec\Phi(\zhat;\mu)= U_3(\mu,\mu_0)\cdot\vec\Phi(\zhat;\mu_0)\qquad
  U_3(\mu,\mu_0)=\exp\bigg[\frac{2\gamma_T(3)}{\beta_0}\log\bigg(\frac{\as(\mu)}{\as(\mu_0)}\bigg)\bigg] .
\label{eq:Uop}
\end{equation}
Again, the $\mu$ evolution of the cumulant resums logs of $Q^2\zhat/Q^2 = \zhat$ as the FEC runs from $\mu \sim Q$ to $\mu_0 \sim Q\sqrt{\zhat}$.

The IR evolution of the coefficients and the collinear fragmentation functions used in the region (i) matching also simplify once the momentum fraction is integrated over, since the $N=2$ Mellin moments have well defined multiplicative RG equations
\begin{equation}
\begin{aligned}
    &\mu_Q^2\frac{d}{d\mu_Q^2}{\cal C}_{ij} = \frac{\alpha_s}{2\pi}\sum_k{\cal C}_{ik}\gamma_{T,kj}(2)\\
    &\mu_Q^2\frac{d}{d\mu_Q^2}D_{i\to\cal H}^{(2)} = -\frac{\alpha_s}{2\pi}\sum_j\gamma_{T,ij}(2) D_{j\to\cal H}^{(2)}
\end{aligned}
\end{equation}
which are used to evolve from the integrated FEC scale, $\mu_Q\sim Q\sqrt{\zhat}$, to the scale $\mu_Q \sim 2m_Q$, where the fragmentation function moments are perturbatively evaluated by matching onto NRQCD. 

In region (ii), the $\mu$ evolution keeps its convolution form in Eq. (\ref{eq: phi RG}), because the lower boundary condition from the NRQCD matching yields a complicated function of $\zhat$ so the rescaling during evolution, $\zhat\to y^2\zhat$, changes the RG non-trivially. Therefore we solve the full RG equation for the integrated region (ii) numerically using a Runge-Kutta method. However, in the limit that $\zhat Q^2\ll M_{\cal H}^2$ the differential FEC in Eq. (\ref{eq:GLO}) becomes independent of $\zhat$ (due to the deadcone effect). When this happens, the non-contact cumulant becomes linear in $\zhat$ and the RG simplifies to the multiplicative form
\begin{equation}
    \mu^2 \frac{d}{d\mu^2} \Phi_i(\hat{z},\mu) = -\frac{\alpha_s}{2\pi}\sum_{j}\gamma_{T,ij}(5)  \zhat~\Phi^{(0)}_j(\mu)
\end{equation}
where $\Phi^{(0)}_j(\mu) \equiv \Phi_{j}(\hat{z},\mu)/\zhat  $ in the limit $\zhat Q^2 \ll M^2$. Due to the rescaling $\zhat \to y^2\zhat$ in the evolution, the small $\zhat$ limit shifts the moment of Eq. (\ref{eq: phi RG}) from $N=3$ to $N=5$. This change in the anomalous dimension generates a greater suppression due to evolution the the region (i) evolution. The analytic solution to the RG in the dead-cone region provides a useful consistency check against the numerical implementation for the full region (ii).

\section{Numerical results and discussion}
\label{sec:numerics}

In this section, we present numerical predictions for QECs in collinear limit. As a simple observable, we study the QECs for $e^+e^- \to {\cal H} + X$ at large momentum transfers $Q\gg M_\Hc$. We study the cross sections differential in the fundamental scale $Q^2z$ so that clear statements about the scaling of the QEC can be made. We restrict our analysis to the QEC integrated over the momentum fraction, but the discussion here can be generalized to the QEC differential in the momentum fraction as well. For the collinear factorization of the cross section in terms of FECs to be valid, we restrict ourselves to the kinematic region $Q^2z \ll Q^2$.

\begin{figure}
    \centering
    \includegraphics[width=1\linewidth]{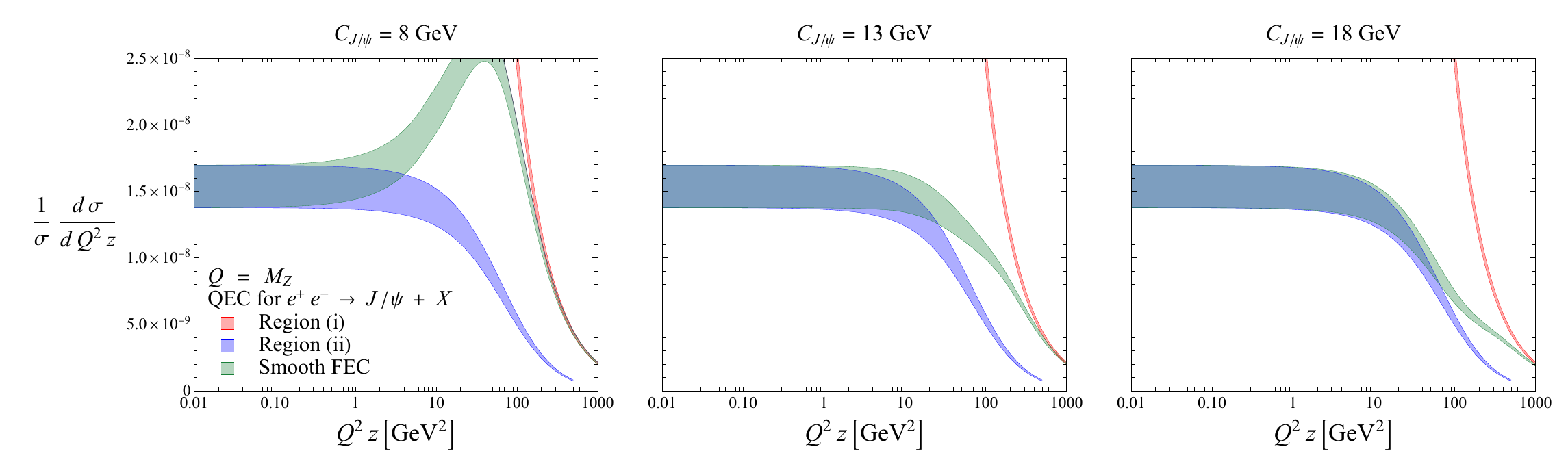}
    \caption{Different regions for the QEC with interpolations between the regions shown for different choices of the parameter $C_\psi$.}
    \label{fig: First plot}
\end{figure}

First, we demonstrate the key features and differences between regions (i) and (ii) by plotting the analytic expressions for each separately.
Fig. \ref{fig: First plot} illustrates the formal predictions for each region of the $e^+e^- \to J/\psi+X$ QEC at $Q=M_Z$. The LDMEs used for $J/\psi$ production are given in Tab. \ref{tab: LDMEs}. We evolve the FECs in both regions to the hard scale $\mu \sim Q$ according to the procedures outlined in Sec. \ref{sec: RG evolution}. The uncertainties are generated by varying the factorization scale from $Q/2$ to $2Q$. Uncertainties from the LDMEs are not included. Region (i), given by the red band, demonstrates the usual behavior for energy correlators in the collinear limit. It grows characteristically as $1/(Q^2z)$ and would increase without bound as $Q^2z$ shrinks because it is not sensitive to the quarkonium mass scale. On the other hand, region (ii), given by the blue curve, plateaus for $Q^2z \lesssim M_{\Hc}^2$ as the gluon radiation gets cutoff by the heavy quark mass. This is the hallmark of the classic dead-cone effect, where radiation is suppressed due to the heavy quark mass scale \cite{Craft:2022kdo}. Interestingly, because we pick a fixed scale, $\mu_0 = 2m_c$, for the lower boundary of the evolution in region (ii), the contact terms in the FEC do not contribute and thus at this order the FEC in region (ii) is entirely given by the charm fragmentation mechanism. This means that at the order we work the height of the plateau is proportional only to the color-singlet LDME. We expect that the other fragmentation mechanisms, like light quark fragmentation and gluon fragmentation mechanisms will also have plateau heights proportional to the color-octet matrix elements, making this region ideal for constraining these parameters. Region (ii) is also interesting when $Q^2\zhat \gg M_\Hc^2$ because it is much more strongly suppressed than region (i) in this limit due to the $1/(Q^2z)^2$ scaling behavior. As discussed in section \ref{sec: FEC calc}, this is because region (ii) accesses the double parton fragmentation mechanism, which is fundamentally different than the single collinear parton splitting in region (i). The relative enhancement of region (i) is also in part due to its mixing with the gluon fragmentation mechanism, which is set to zero in region (ii) since gluon fragmentation in this limit is pure contact term at the order we are working. These two factors lead to a clear mismatch between the regions, which is well illustrated in Fig. \ref{fig: First plot}. 

\begin{table}[t]
\centering
\begin{tabular}{|c|c|c|}
\hline
    States & $\Otsosing$ ($\times$ GeV$^3$)& $\Otsooct$ ($\times 10^{-2}$ GeV$^3$)\\
    \hline
     $J/\psi$ \cite{Brambilla:2024iqg} & 1.16 &  1.05 \\
     $\Upsilon(1S)$ \cite{Brambilla:2022ayc} & 9.28  &  2.96\\
     \hline
\end{tabular}
\caption{LDMEs used in the numerical analysis for both the analytic curves and the PYTHIA simulations. LDME uncertainties are not used.}
\label{tab: LDMEs}
\end{table}

The mismatch causes the QEC to experience a discontinuity during the transition between regions. To make a continuous prediction for the cross section, we define the phenomenological ``smooth FEC" as a weighted average \cite{Echevarria:2018qyi} evaluated at the scale $\mu \sim Q$ so that it can be used to compare against a range of $Q^2\zhat$ values
\begin{equation}
    {\cal D}_{s}(Q^2\zhat;\mu) = w_i {\cal D}_{i}(\zhat Q^2;\mu)+w_{ii} {\cal D}_{ii}(\zhat Q^2,M_{\Hc}^2)
\end{equation}
where the weights are given by 
\begin{equation}
    w_i = \frac{Q^2\zhat/{C}_{\Hc}^2}{Q^2\zhat/C^2_{\Hc}+C^2_{\Hc}/Q^2\zhat}, \quad \quad w_{ii} = \frac{C^2_{\Hc}/Q^2\zhat}{Q^2\zhat/C^2_{\Hc}+C^2_{\Hc}/Q^2\zhat},
\end{equation}
such that $w_i +w_{ii} = 1.$ The constant ${C}_{\Hc}$ must be chosen to ensure that the transition between regions (i) and (ii) well-behaved. Since, under the limit $Q^2\zhat \gg M^2_\Hc$, region (i) roughly scales as $ \alpha^3_s C_F /(2\pi Q^2\zhat)$ and region (ii) scales as $\alpha^2_s M_{\Hc}^2/(Q^2\zhat)^2$ 
the 
two are parametrically of the same size
when $Q^2\zhat \sim 2\pi M^2_\Hc/(\alpha_sC_F)$. Therefore, as a phenomenological choice we pick ${C}_{\Hc} = M_\Hc/\sqrt{\alpha_sC_F/(2\pi)}$. For charmonium this is roughly 13 Gev. For bottomonium, it is approximately 50 GeV. In Fig. \ref{fig: First plot}, the ``smooth" cross section is compared against regions (i) and (ii) for a few choices of $C_\psi$ near the estimated value. Importantly, the smooth result must agree with region (i) in the limit that $Q^2\zhat \gg M_\Hc^2$ and with region (ii) when $Q^2\zhat \sim M_\Hc^2$ and we find that it does with our choices for $C_{\psi}$, with $C_\psi = 13$ GeV in particular generating very reasonable behavior. A more naive choice of $C_\Hc = M_\Hc$ does not create a well-behaved transition because it allows region (i) to grow rapidly past the plateau. 

\begin{figure}
    \centering
    \includegraphics[width=\linewidth]{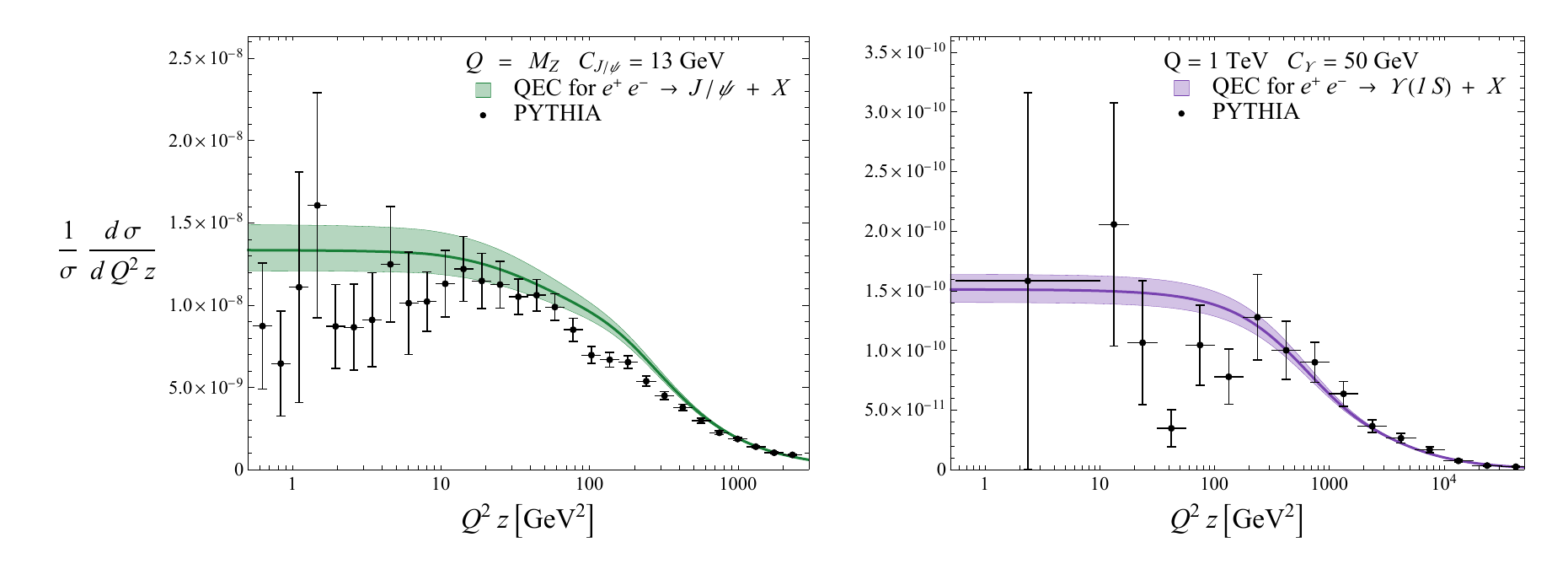}
    \caption{QEC for both $J/\psi$ and $\Upsilon$ production compared with PYTHIA in the collinear limit.}
    \label{fig: Pythia comparison}
\end{figure}

In the face of no experimental data for this process, we compare our predictions for the factorized QEC with Monte Carlo simulations generated using {\rm PYTHIA} 8.3 \cite{Bierlich:2022pfr} combined the NRQCD timelike parton shower from Ref. \cite{Cooke:2023ldt} for both $J/\psi$ and $\Upsilon(1S)$ states. We generate 10 million events each for $e^+e^- \to$ hadrons at $Q = M_Z$ and $Q = 1$ TeV. In the $Q = M_Z$ simulation, we tag all events including a $J/\psi$ to study the $e^+e^- \to J/\psi + X$ QEC. For $Q = 1$ TeV we study the analogous $\Upsilon(1S)$ QEC, where the large $Q$ value ensures that the fragmentation contribution is clearly visible\footnote{With $Q = M_Z$, the collinear limit does not cleanly probe the fragmentation mechanism in $\Upsilon(1S)$ production, since power corrections for the region (i) analysis go like $M_\Upsilon/(Q\sqrt{z})$, which can very be large due to the large mass of the Upsilon. }. We turn off feed down so that only direct quarkonium production is measured. The results of our comparison are shown in Fig. \ref{fig: Pythia comparison}. As a first comment, we caution that the simulation results should not be taken too seriously, as there is an ambiguity about what scale the strong coupling should be evaluated at when generating the heavy $Q\bar{Q}$. This ambiguity is similar to the problems encountered when studying quarkonium production in jets with PYTHIA, where the quarkonium is commonly produced at the wrong stage during the parton shower in the jet \cite{Bain:2016clc, Bain:2017wvk, Copeland:2025osx}. We choose to evaluate one power of the strong coupling at the $p_T$ of the QCD shower and two powers at $\sqrt{s_M}$ where $s_M$ is the invariant mass of the parton branching to the quarkonium, which is similar to the philosophy of region (i). We also require that both PYTHIA and the analytic curves use the same values of the LDMES, given in Tab. \ref{tab: LDMEs}. We find that these choices provide good agreement with our analytic predictions for both QECs. For $Q^2z \sim M_\Hc^2$, the PYTHIA simulations acquire large uncertainties due to poor statistics but it is encouraging that the height of the plateaus for both the analytic QEC and the Monte Carlo agree (within uncertainties). Also, we find that region (i) has the best agreement with PYTHIA for both QECs, which could have been expected because PYTHIA is well-tuned to capture the dynamics of the parton shower. The relative agreement in the transition region also supports our phenomenological choices for the $C_\Hc$ parameters for both the $\Upsilon$ and $J/\psi$. Lastly, we comment that, for both QECs, the $Q^2z \gg M_{\Hc}^2$ region is very sensitive to the choice of the $\Otsooct$, making this portion of the observable a prime candidate for extracting the matrix element. The $Q^2z \sim M_\Hc^2$ plateau, on the otherhand, is dominated by $\Otsosing$, as previously mentioned. To further constrain the LDMEs for various quarkonium states, experimental measurements of the QECs in the collinear limit will be necessary. The agreement between PYTHIA and the analytic curves was only found because we required both approaches to use the same LDME values. This highlights the sensitivity of the collinear QEC to the LDME inputs, presenting an exciting opportunity to constrain quarkonium production dynamics with high precision in the future.

\section{Conclusion}

In this paper, we have performed an EFT analysis of the QEC in the collinear limit for the first time. We factorized the QEC in $e^+e^-$ collisions in terms of a hard function and a fragmenting energy correlator with a quarkonium particle in the final state. We then discussed possible hierarchies between scales that may appear in the quarkonium FEC and argued how these hierarchies measure distinct forms of radiation during the production of the quarkonium state. We calculated the FEC under two different hierarchies, (i) when the collinear scale is much larger than the quarkonium mass, $Q^2z \gg M_{\cal H}^2$, and (ii) when the two scales are parametrically similar, $Q^2z \sim M_{\cal H}^2$. In region (i), we computed the matching of the FEC onto the collinear fragmentation functions for partons fragmenting to quarkonium states. We derived the UV and IR evolutions of the matching coefficients and discussed how the fragmentation functions can also be evaluated by matching onto NRQCD and running to the collinear scale, $Q\sqrt{z}$. In region (ii), we showed how the FEC can be evaluated by directly matching onto NRQCD at the scale $2m_Q$. We demonstrated how this matching prescription accesses a fundamentally different production mechanism from region (i). Finally, we discussed how both regions can be properly evolved to the hard scale in the cross section factorization and we studied how both regions can be consistently implemented to make smooth predictions numerically. We find good numerical agreement with PYTHIA simulations. 

This work establishes an exciting new framework with which to study quarkonium production. Fragmentation has long been studied within the context of NRQCD, but by measuring the FEC, which is differential in the additional scale $Q^2z$, many new aspects of quarkonium production can be probed. For example, because the FEC has already been cleanly factorized from the hard scale, it is not a problem  (theoretically) to access the small $Q^2z$ region for quarkonium production, which should provide insight into small transverse momentum dynamics \cite{Copeland:2023wbu, Echevarria:2019ynx, Fleming:2019pzj, Echevarria:2023dme, Echevarria:2024idp, Echevarria:2025oab}. Moreover, weighting the cross section by the energy of the quarkonium should suppress endpoint divergences that frequently plague NRQCD matching calculations of the fragmentation functions and generate huge uncertainties \cite{Chung:2024jfk, Chung:2026guh, Chung:2026mii}. This should enable higher precision theoretical calculations of quarkonium production than before. For this reason, we expect the quarkonium FEC to enable very precise extractions of the poorly constrained LDMEs. We also expect that a spin decomposition of the FEC should allow a robust study of quarkonium polarization during fragmentation, perhaps providing insight into quarkonium polarization at small transverse momenta, where there is still tension between NRQCD predictions and experimental measurements \cite{LHCb:2013izl, Brambilla:2024iqg, Copeland:2023wbu, Copeland:2023qed}. Finally, quarkonium particles serve as excellent probes of nuclear matter so it would be a worthwhile effort to combine the FEC formalism for quarkonium production with recent advances using energy correlators to study heavy ion collisions \cite{Makris:2019ttx, Ke:2025ibt, Vitev:2026xro, Mecaj:2026bsw}. All of these directions should be explored in future work.

\appendix

\acknowledgments

The authors thank Samuel F. Romera for inspiration on how to model the smooth FEC. M.C. is supported by the US Department of Energy through the Los Alamos National Laboratory. Los Alamos National Laboratory is operated by Triad National Security, LLC, for the National Nuclear Security Administration of the U.S. Department of Energy (Contract No. 89233218CNA000001). Research presented in this article was supported by the Laboratory Directed Research and Development program of Los Alamos National Laboratory under project numbers 20261547PRD4 and 20270137ER. S. F. is supported by the U.S. Department of Energy, Office of
Science, Office of Nuclear Physics, under award No. DE-FG02-04ER41338. We acknowledge the use of Chat GPT Astra 6.2 to help generate the figures and simulations, and to help check the text for consistency. Claude Opus 5.5 was also used to assist with the stereographic projections derived in Appendix \ref{app:stereo}.
\appendix

\section{Stereographic projections}
\label{app:stereo}

The standard EEC measurement is written in terms of
$z=\tfrac12(1-\cos\theta_{ij})$, with $\theta_{ij}$ the angle between the two detected
particles. For two particles in the same collinear sector, with vanishing total transverse
momentum, $\vec p_{i\perp}=-\vec p_{j\perp}=\kperp$, $p_i^-=y\,p^-$ and $p_j^-=(1-y)p^-$, one has
\be
  \tan\theta_i=\frac{2y\,p^-k_\perp}{y^2(p^{-})^2-k_\perp^2-m_i^2},
  \qquad
  \tan\theta_j=\frac{2(1-y)\,p^-k_\perp}{(1-y)^2(p^{-})^2-k_\perp^2-m_j^2},
\ee
and, since both particles are forward and coplanar, the angles add,
\be
  \tan\theta_{ij}=
  \frac{\big[(1-y)^2(p^{-})^2-k_\perp^2-m_j^2\big]2y\,p^-k_\perp
       +\big[y^2(p^{-})^2-k_\perp^2-m_i^2\big]2(1-y)p^-k_\perp}
       {\big[(1-y)^2(p^{-})^2-k_\perp^2-m_j^2\big]\big[y^2(p^{-})^2-k_\perp^2-m_i^2\big]
        -4y(1-y)(p^{-})^2k_\perp^2}.
\label{eq:exactangle}
\ee
Expanding in $\lambda$,
\be
  \tan\theta_{ij}\;\longrightarrow\;\frac{2k_\perp}{p^-\,y(1-y)}
  \Big(1+\mathcal{O}(\lambda^2)\Big),
  \qquad
  z\;\longrightarrow\;\frac{k_\perp^2}{(p^-)^2y^2(1-y)^2} .
\label{eq:LPangle}
\ee
The leading term of Eq.~\eqref{eq:LPangle} is homogeneous but the full $\theta_{ij}$ is not. If the
standard measurement $\delta\big(z-\tfrac12(1-\vn_1\cdot\vn_2)\big)$ is inserted between the
detectors, the localizing delta functions in the energy flow operators convert it back into the exact
angle \eqref{eq:exactangle}, reintroducing the inhomogeneity. What is needed is a measurement
operator that returns the right-hand side of Eq.~\eqref{eq:LPangle} exactly, with the remainder
appearing as explicit subleading-power operators. This is achieved by writing the detectors in
stereographic (celestial) coordinates.

Let $\uhat$ be a unit vector piercing the celestial sphere at $P$, and let $\vw$ be the point at
which the line from the south pole $S=(0, 0,-1)$ to $P$ crosses the equatorial plane. Let
$\sin\theta=|\vec u_\perp|$ and $\cos\theta=u_z$, then the equation for the line connecting $S$ to $P$ 
is given by $X_z(t)=-1+t(u_z+1)$. It crosses $X_z=0$ at
at $t=1/(1+u_z)$, so that
\be
  \vw(\uhat)=\frac{\vec u_\perp}{1+u_z},
  \qquad
  |\vw|=\frac{\sin\theta}{1+\cos\theta}=\tan\frac{\theta}{2},
  \qquad
  \dd\Omega=\frac{4\,\dd^2\vw}{(1+|\vw|^2)^2} .
\label{eq:jacobian}
\ee
The measure \eqref{eq:jacobian} is conformally flat, which is the structural reason this chart
is well adapted to collinear physics. Since a delta function transforms inversely to the measure
%
\be
  \delta^{(2)}(\vn-\hat p_i)=\frac{\big(1+|\vw_i|^2\big)^2}{4}\;
  \delta^{(2)}\!\big(\vw-\vw_i\big),\qquad \vw_i\equiv\vw(\hat p_i),
\label{eq:deltachart}
\ee
and the change of chart is free. Applying the projection to a particle with momentum $p$:
$\vec u_\perp=\vec k_{\perp i}/|\vec p_i|$ and $u_z=p_i^z/|\vec p_i|$ so
\be
  \vw_i=\frac{\vec k_{\perp i}}{|\vec p_i|+p_i^z}
  \;=\;\frac{\vec k_{\perp i}}{\nbar\cdot p_i},
\label{eq:wmassive}
\ee
for a massless particle. Thus the SCET label $\kperp/(\nbar\cdot p)$ {\it is} the celestial position of a 
massless particle; this is why the equatorial chart, rather than the tangent plane at the north pole, is 
the correct one. 

\subsection{The SCET energy correlator operator and the boost-invariant angle}
\label{sec:eecop}

Inserting Eqs.~\eqref{eq:jacobian} and \eqref{eq:deltachart} into the two-detector correlator,
all conformal factors cancel and the detectors are localized at the celestial positions
$\vw_i=\vec k_{\perp i}/(\nbar\cdot p_i)$. For two particles in one collinear sector with
$\vec p_{i\perp}=-\vec p_{j\perp}=\kperp$, $p_i^-=yp^-$, $p_j^-=(1-y)p^-$ (so that $y$ is lightcone
momentum fraction),
\be
  \vw_i-\vw_j=\frac{\kperp}{y\,p^-}+\frac{\kperp}{(1-y)p^-}
  =\frac{\kperp}{p^-\,y(1-y)},
\ee
so that $|\vw_i-\vw_j|^2$ reproduces the leading-power angle of Eq.~\eqref{eq:LPangle}.

The variable $z$ itself is problematic because it is not invariant under a boost
along the lightcone direction. Instead the FEC is better written in terms of the rescaled angle variable:
\be
  \zhat\;\equiv\;\frac{(p^-)^2}{Q^2}\;z
  \;=\;\frac{k_\perp^2}{Q^2\,y^2(1-y)^2},
\label{eq:zhat}
\ee
with $Q$ a fixed external scale which makes $\zhat$ dimensionless. We then introduce the rescaled
celestial coordinate
\be
  \vwh_i\equiv\frac{\nbar\cdot p}{Q}\,\vw_i=\frac{\vec k_{\perp i}}{x_i\,Q},
  \qquad
  x_i\equiv\frac{\nbar\cdot p_i}{\nbar\cdot p},
\label{eq:whatdef}
\ee
in terms of which $\zhat=|\vwh_1-\vwh_2|^2$. The SCET energy correlator measurement
operator is then
\be
  \int \dd\Omega_1\int \dd\Omega_2\;\Enb(\vn_1)\,\Enb(\vn_2)\;
  \delta\!\Big(\zhat-\big|\vwh_1-\vwh_2\big|^2\Big) .
\label{eq:SCETEEC}
\ee
This definition is homogeneous in the SCET power counting and $\int\dd\zhat$ returns the energy-weighted 
fragmentation function.

With $w=\tan\frac\theta2$ one has
\be
  \frac{\dd}{\dd\theta}\tan\frac\theta2=\frac{1}{1+\cos\theta}=\frac{1}{2\cos^2\frac\theta2},
  \qquad
  \dd\theta=\frac{2}{1+w^2}\,\dd w,
  \qquad
  \sin\theta=\frac{2w}{1+w^2},
\ee
and therefore $\dd\Omega=\sin\theta\,\dd\theta\,\dd\phi=4\,\dd^2\vw/(1+|\vw|^2)^2$, which is
Eq.~\eqref{eq:jacobian}. Equivalently, pulling back the round metric with
$\uhat(\vw)=\frac{1}{1+w^2}(2\vw,\,1-w^2)$ gives
$g_{ij}=\partial_i\uhat\cdot\partial_j\uhat=4\delta_{ij}/(1+w^2)^2$, all anisotropic $w_iw_j$
structures cancelling. As checks, $\int\dd\Omega=4\pi$ and $\int\dd\Omega\,u_z^2=4\pi/3$ are
reproduced.

For the two-detector correlation there is an exact chordal identity in this chart,
\be
  \frac{1-\vn_1\cdot\vn_2}{2}
  =\frac{|\vw_1-\vw_2|^2}{\big(1+|\vw_1|^2\big)\big(1+|\vw_2|^2\big)},
\label{eq:chordal}
\ee
so that $z=|\vw_1-\vw_2|^2\big(1+\mathcal{O}(\lambda^2)\big)$: the flat distance squared in
celestial coordinates. The curvature of the sphere therefore enters as a second, independent
relative $\mathcal{O}(\lambda^2)$ correction, distinct from the mass aberration of
Eq.~\eqref{eq:wmassive}. Expanding the delta makes the latter an explicit subleading
operator,
\be
  \delta^{(2)}\big(\vw-\vw_i\big)
  =\delta^{(2)}\!\Big(\vw-\tfrac{\vec k_{\perp i}}{\nbar\cdot p_i}\Big)
  -\frac{m_i^2\,\vec k_{\perp i}}{(\nbar\cdot p_i)^3}\cdot\vec\nabla_{\vw}\,
   \delta^{(2)}\!\Big(\vw-\tfrac{\vec k_{\perp i}}{\nbar\cdot p_i}\Big)+\mathcal{O}(\lambda^4).
\ee

\section{Integrated matching coefficients}
\label{app: integrated coefficients}
%

In this section we present the coefficients that appear in the region (i) matching once the momentum fraction is integrated over. These can be related to the unintegrated coefficients by ${\cal C}_{ij} = \int dy C_{ij} (y)$. We find the coefficients to be,
\begin{equation}
\begin{aligned}
    {\cal C}_{QQ}(\zhat;\mu,\mu_Q) =& \delta(\zhat)+\frac{\alpha_s(\mu)C_F}{2\pi}\bigg[\bigg(-\frac43\log\frac{Q^2}{\mu_Q^2}+\frac{25}{12}\log\frac{Q^2}{\mu^2}-\frac{37}{12}\bigg)\delta(\zhat)
    +\frac{3}{4}\frac{1}{\zhat_+} \bigg],\\
    {\cal C}_{Qq}(
    \zhat;\mu,\mu_Q)  =&0,\\
    {\cal C}_{Qg}(\zhat;\mu,\mu_Q) =& \frac{\alpha_s(\mu)C_F}{2\pi}\bigg[\bigg(\frac43 \log\frac{Q^2}{\mu_Q^2}-\frac{7}{12}\log\frac{Q^2}{\mu^2}-\frac{37}{12}\bigg)\delta(\zhat)
    +\frac34\frac{1}{\zhat_+} \bigg],\\
    {\cal C}_{qQ}(
    \zhat;\mu,\mu_Q)  = & 0,\\
 {\cal C}_{qq}(
    \hat{z};\mu,\mu_Q)  = & \delta(\zhat)+\frac{\alpha_s(\mu)C_F}{2\pi}\bigg[\bigg(-\frac43\log\frac{Q^2}{\mu_Q^2}+\frac{25}{12}\log\frac{Q^2}{\mu^2}-\frac{37}{12}\bigg)\delta(\zhat)+\frac34\frac{1}{\zhat_+}\bigg]\\
    {\cal C}_{qg}(\zhat;\mu,\mu_Q) =& \frac{\alpha_s(\mu)C_F}{2\pi}\bigg[\bigg(\frac43 \log\frac{Q^2}{\mu_Q^2}-\frac{7}{12}\log\frac{Q^2}{\mu^2}-\frac{37}{12}\bigg)\delta(\zhat)
    +\frac34\frac{1}{\zhat_+} \bigg]\\
    {\cal C}_{gQ}(\zhat;\mu,\mu_Q) =& \frac{\alpha_s(\mu)}{\pi}T_F\bigg[\bigg(\frac{1}{3}\log\frac{Q^2}{\mu_{Q}^2}-\frac{7}{30}\log\frac{Q^2}{\mu^2}-\frac{7}{25} \bigg)\delta(\zhat)+\frac1{10}\frac{1}{\zhat_+} \bigg]\\
     {\cal C}_{gq}(\zhat;\mu,\mu_Q) =& \frac{\alpha_s(\mu)}{\pi}(n_f-1)T_F\bigg[\bigg(\frac13\log\frac{Q^2}{\mu_{Q}^2}-\frac{7}{30}\log\frac{Q^2}{\mu^2}-\frac{7}{25}\bigg)\delta(\zhat)+\frac{1}{10}\frac{1}{\zhat_+} \bigg]\\
     {\cal C}_{gg}(
    \zhat;\mu,\mu_Q)  = & \delta(\zhat)+\frac{\alpha_s(\mu)}{2\pi}\bigg[\bigg(-\frac{2}{3}{n_f}T_F\log\frac{Q^2}{\mu_Q^2}\\
    &+(\frac75 C_A + \frac23 n_f T_F)\log\frac{Q^2}{\mu^2}-\frac{449}{75}C_A\bigg)\delta(\zhat)+\frac{14}{10}C_A\frac{1}{\zhat_+}\bigg].
\end{aligned}
\label{eq: Cijs integrated}
\end{equation}

 Interestingly, the integrated coefficients can also be used as a consistency check on the calculation because combining all coefficients for quark initial states, and likewise for gluon initial states, reproduces the one loop perturbative calculation of the EEC quark and gluon jet functions, respectively \cite{Dixon:2019uzg}.

\bibliography{main}

\end{document}